\documentclass[a4paper,11pt]{article}
\usepackage{graphicx,amssymb,amstext,amsmath,mathabx,mathtools,esvect}

\usepackage{floatflt}
\usepackage{subcaption,ragged2e}
\usepackage[dvipsnames]{xcolor}

\usepackage{etoolbox}
\apptocmd{\thebibliography}{\justifying}{}{}

\definecolor{cbl}{rgb}{0,0,1}                

\newcommand{\bc}{\begin{center}}
\newcommand{\ec}{\end{center}}
\def\ba#1{\begin{array}{#1}\displaystyle}
\newcommand{\ea}{\end{array}}

\newcommand{\beq}{\begin{equation}}
\newcommand{\eeq}{\end{equation}}
\newcommand{\beqa}{\begin{eqnarray}}
\newcommand{\eeqa}{\end{eqnarray}}

\newcommand{\bi}{\begin{itemize}}
\newcommand{\ei}{\end{itemize}}

\newcommand{\bra}{\langle}
\newcommand{\ket}{\rangle}

\newcommand{\Tr}{{\rm Tr}}

\newcommand{\TT}{{\cal T}}

\usepackage{cite}

\definecolor{purple_nice}{rgb}{0.4,0.2,0.7}
\definecolor{fuel_blue}{RGB}{42,162,185}
\definecolor{YInMn_blue}{RGB}{46, 80, 144}
\definecolor{ultramarine}{RGB}{63, 0, 255}
\definecolor{KLEIN_blue}{rgb}{0, 0.18, 0.65}
\usepackage[linktocpage=true]{hyperref}
\hypersetup{
    colorlinks=true,
    linkcolor=YInMn_blue,
    citecolor=ultramarine,
    filecolor=fuel_blue,
    urlcolor=KLEIN_blue,
}

\begin{document}
\begin{titlepage}
\vspace{0.2cm}
\begin{center}

{\large{\bf{Let's Twist Again: Arbitrary Cyclic Shifts and Irrational Decay Rates}}}

\vspace{0.8cm} 
{\large \text{Olalla A. Castro-Alvaredo}}

\vspace{0.8cm}
Department of Mathematics, City St George's, University of London,\\ 10 Northampton Square EC1V 0HB, UK\\

\end{center}

\vspace{1cm}
 Branch point twist fields play a prominent role in the analytic computation of entanglement measures of 1+1D quantum field theories, notably in conformal field theories and integrable quantum field theories. The most frequently used field is a symmetry field associated with cyclic permutation symmetry in a (replica) theory consisting of $n$ copies of a given quantum model. Since such a theory is symmetric under any permutations of copies  one can define generalized branch point twist fields corresponding to every possible permutation, including permutations $\sigma_k$ that shift a particular copy $j$ in the set $\{1,2,\ldots,n\}$ to $j\mapsto j+k \,\, {\rm{mod}}\,\, n$.  In this paper I study the properties of some correlation functions involving these more general fields and propose that they be related to replica quantities which generalize known entanglement measures. These quantities carry geometric information about the connectivity of $n$-sheeted Riemann surfaces. I show that a particular analytic continuation in $n$ of the two-point function of fields associated with permutations $\sigma_1, \sigma_{n-k}$ for $\gcd(n,k)=k$ decays exponentially at large distances with universal leading decay rate $2m \sin\frac{\pi}{k+1}$, where $m$ is a mass scale, and that subleading terms have decay rates which reconstruct the mass spectrum of $A_k$ affine Toda field theory. 
 
\vfill

\noindent 
o.castro-alvaredo@city.ac.uk\\
\hfill \today

\end{titlepage}
\section{Introduction}
Branch point twist fields (BPTFs)
are a powerful computational tool in 1+1D quantum field theories (QFTs), particularly in relation to entanglement measures \cite{Calabrese:2004eu,entropy,negativity1,negativity2, Capizzi:2023yka,temporal}. They also play an important role in many other contexts, from the computation of partition functions in non-trivial Riemann surfaces, to the field content of orbifolded theories \cite{kniz,orbifold,Borisov,Bouwknegt,Pakman:2009zz,Lunin:2000yv,Dijkgraaf:1996xw},  and the definition of order and disorder parameters in statistical models \cite{Zuber,Schroer,YZam}. See \cite{RevTwist} for a  comprehensive review of all these applications.  

The relationship between entanglement measures, partition functions in multi-sheeted Riemann surfaces and BPTFs comes about through the ``replica trick" \cite{CallanW94,HolzheyLW94,Calabrese:2004eu,entropy}. In this context there is the following picture: a QFT partition function on an $n$-sheeted Riemann surface is proportional to the trace of the nth power of the reduced density matrix $\rho_A=\Tr_{\bar{A}}(|\Psi\ket\bra\Psi|)$ associated to subsystem $A$ of the theory, here assuming that $|\Psi\ket$ is a pure state and $\bar{A}$ is the complement of $A$. If the Riemann surface consists of cyclically connected Riemann sheets the trace of the $n$th power of this reduced density matrix is directly related to a measure of entanglement known as the $n$th R\'enyi entropy of the state as:
\beq 
S_n=\frac{1}{1-n} \log(\Tr \rho_A^n)\,. 
\eeq 
I call $\frac{\mathcal{Z}_n}{\mathcal{Z}_1^n}:=\Tr \rho_A^n$ the (normalized) replica partition function associated to subsystem $A$. The limit when $n$ tends to 1 of this quantity gives the von Neumann entropy $S=-\Tr(\rho_A \log \rho_A)$, another popular measure of entanglement \cite{bennet}. If the theory lives in one space dimension, as will be the case in this paper, subsystem $A$ will be a not necessarily connected subset of the real line. 
In the replica picture $n$ is an integer greater than 1, the replica number. It was later realised \cite{Calabrese:2004eu,entropy} that this same trace $\Tr \rho_A^n$ can be expressed as a correlation function of BPTFs in a replica QFT constructed as follows:
\medskip 

Consider $n$ identical non-interacting copies of 1+1D QFT. Besides the symmetries that the single copy theory may have, the replica model will have permutation symmetry under exchange of any of the copies. In such a theory, there exists a semi-local quantum field associated with each element of the permutation group. Let us denote by $\TT_n^k$ the field associated with the permutation $\sigma_k: j \mapsto  j+k \mod n$ which maps copy $j$ to copy $j+k$ of the theory, modulo the number of copies $n$. Similarly, $\tilde{\TT}_n^k\equiv {\TT}_n^{n-k}$. In this paper I investigate the properties of this family of fields, especially the normalized ground state connected two-point function 
\beq 
c_n^{1,k}(r):=\frac{\bra \TT^1_n(0)\tilde{\TT}_n^{k}(r)\ket-\bra \TT^1_n\ket \bra \TT_n^{k} \ket}{\bra \TT^1_n \ket \bra \TT_n^{k} \ket}
\label{cnk}
\eeq 
generalizing results from \cite{entropy} and \cite{ourneg} for massive integrable QFTs.
I will also consider two- and three-point functions in critical models, generalizing results from \cite{negativity1,negativity2}. I find that in the limit $n\rightarrow 1$, which is of particular interest in the context of entanglement, two-point functions of the type (\ref{cnk}) in massive IQFTs decay exponentially, with leading irrational decay rates. It is worth emphasizing that this is not the first time that BPTFs associated to different elements of the permutation group feature in the entanglement literature. In particular, they have recently been employed in the definition of a measure of multi-partite entanglement known as multi-entropy \cite{multientropy}. The similarities and differences with respect to the present work will be discussed in more detail in Section \ref{conc}.
\medskip 

The paper is organized as follows: In Section \ref{BPTF} I discuss the main properties of the fields $\TT_n^k$ in CFT, including their operator product expansions (OPEs), two- and three-point functions. In Section~\ref{Sec3} I consider massive IQFTs and review the properties of the form factors of BPTFs, focussing on two-particle form factors. I compute the leading term in the large-distance expansion of (\ref{cnk}) and its limit when the replica number $n$ tends to 1 from values $n|k$. I conclude in  Section \ref{conc}. 

\section{Generalized Replica Quantities from BPTFs}
\label{BPTF}
Let $\TT_n:=\TT_n^1$ and $\tilde{\TT}_n:=\tilde{\TT}^1_n$ be the BPTFs as described in \cite{entropy}, that is the symmetry fields associated with cyclic permutation symmetry of all copies,  $\sigma_1: j\mapsto j+1 \mod n$ and  ${\sigma}_{n-1}: j\mapsto j-1 \mod n$  for each copy $j=1,\ldots, n$. In a 1+1D CFT these fields are primary fields of the replica model and their conformal dimensions are known \cite{kniz,orbifold,Borisov,Bouwknegt}. We have
\beq 
\TT_n(0) \tilde{\TT}_n(z)\sim  |z|^{-4\Delta_n} {\bf{1}}+\cdots \quad \mathrm{where} \quad 
\Delta_n=\frac{c}{24}\left(n-\frac{1}{n}\right),
\label{dim}
\eeq 
which is the OPE of the BPTF and its hermitian conjugate. Here
$c$ is the central charge of the CFT and ${\bf{1}}$ is the identity field. However if we consider instead
\beq 
\TT_n(0) {\TT}_n(z)\sim  |z|^{-4\Delta_n+2\Delta_{n}^{(2)}} C_{11}^{2} \TT_n^2(0)+\cdots
\label{4}
\eeq 
we find a new field $\TT_n^2(0)$ associated to the permutation symmetry: $\sigma_2: j\mapsto j+2 \mod n$ ($C_{11}^{2}$ are the conformal three-point couplings). It was noted in \cite{negativity1,negativity2} that the conformal dimension $\Delta_{n}^{(2)}$ of this new field depends on whether $n$ is even or odd. For $n$ odd the permutation $\sigma_2$ is equivalent to $\sigma_1$ under relabelling of copies and $\Delta_n^{(2)}=\Delta_n$. For $n$ even $\TT_n^2=\TT_{\frac{n}{2}} \otimes \TT_{\frac{n}{2}}$ so $\Delta_n^{(2)}=2\Delta_{\frac{n}{2}}$.  From the QFT viewpoint many other symmetry fields with similar properties can be constructed. However,  the fields $\TT_n$, $\TT_n^2$ and their hermitian conjugates are special because their correlation functions play an important role in the definition of certain entanglement measures. Typically, the R\'enyi entropies of a connected region of length $r$ would be obtained as 
\beq 
S_n=\frac{1}{1-n}\log (\varepsilon^{4\Delta_n}\bra \TT_n(0)\tilde{\TT}_n(r)\ket)\,,
\label{5}
\eeq 
which, employing (\ref{dim}) in the limit $n\rightarrow 1$ gives the famous logarithmic scaling of the von Neumann entropy $S=\frac{c}{3}\log \frac{r}{\varepsilon} $ \cite{CallanW94,HolzheyLW94,Calabrese:2004eu}, with $\varepsilon$ a UV cut-off. 

The logarithmic negativity is an entanglement measure of non-complementary, adjacent regions \cite{Eisert2, VW, negativity1, negativity2, ourneg}. It can be defined as the limit $n\rightarrow 1$ from even values of $n$ of the four-point function
\beq 
\mathcal{E}_n=\log(\varepsilon^{8\Delta_n}\bra \TT_n(r_1)\tilde{\TT}_n(r_2)\tilde{\TT}_n(r_3)\TT_n(r_4) \ket)\,,
\label{6}
\eeq 
and, in the limit of adjacent regions $r_2 \rightarrow r_3$, it produces the correlator $\bra \TT_n(r_1)\tilde{\TT}^2_n(r_2)\TT_n(r_4) \ket$. Here we find the field $\tilde{\TT}_n^2$ whose conformal dimension has been discussed above. The conformal properties of this three-point correlator have been discussed in \cite{negativity1,negativity2}.

\medskip
The definitions (\ref{5}) and (\ref{6}) in terms of BPTFs are quite generic and can be employed both for massive and massless theories. Our aim is to generalize these definitions to ones based on fields of the family $\TT_n^k$. I associate these correlators with generalized entanglement measures which carry information about the conformal field theory, the geometry of the Riemann surface and the mass spectrum of excitations (in gapped theories). I start by considering CFTs. 

\subsection{Generalized Measures in Conformal Field Theory}
There is a whole family of primary fields $\TT_n^k$ with $k\in \mathbb{Z}_n$, associated with permutations $\sigma_k: j\mapsto j+k \mod n$ and OPEs of the form
\beq 
\TT_n^{k_1}(0) {\TT}_n^{k_2}(z)\sim  |z|^{-2\Delta_n^{(k_1)}-2\Delta_n^{(k_2)}+2\Delta_{n}^{(k_1+k_2)}} C_{k_1 \,k_2}^{k_1+k_2} \TT_n^{k_1+k_2}(0)+\cdots
\eeq 
Although we have a priori $n$ fields $\TT_n^k$, with $\TT_n^1=\TT_n$ corresponding to the standard BPTF introduced in the previous section and $\TT_n^n=\mathbf{1}$ the identity field, the fact is that, inside correlation functions, not all of these fields are distinct. This is because correlation functions must be invariant under relabelling of copies and this relabelling maps fields to each other. In this sense, whether or not the fields $\TT_n^{k_1}$ and $\TT_n^{k_2}$ are distinct inside a correlator depends on the relationship between the numbers $n$, $k_1$ and $k_2$. We have in fact the following property of permutations: 

\medskip
\noindent\fbox{%
    \parbox{\textwidth}{%
        The permutation $\sigma_k: j\mapsto j+k \mod n$ decomposes into $g$ disjoint cycles, where $g:={\rm gcd}(n,k)$ is the greatest common divisor of $n$ and $k$ and each cycle has length $\frac{n}{g}$. 
    }%
}
\medskip

 For example, for $k=2$ and $n$ even,  $g=2$ and so the permutation decomposes into two disjoint cycles of length $\frac{n}{2}$, one for the even indices and one for the odd, whereas for $n$ odd,  $g=1$  and there is no decomposition (this explains the conformal dimensions of the field $\TT_n^2$ as discussed after equation (\ref{4})). Similarly, if $k=4$ and $n$ is even but not divisible by 4, $4\nmid n$, the permutation still decomposes into two disjoint cycles of length $\frac{n}{2}$ because $g=2$ and these cycles still separate even and odd indices. Therefore, for $n$ even and $4 \nmid n$ the fields $\TT_n^2$ and $\TT_n^4$ are identical {\it under relabelling of copies} and have the same conformal dimensions. 

In general, the relabelling of copies that maps the family $\{\TT^k_n\}$
into itself is $j \mapsto a j \bmod n$ with $\gcd(a,n)=1$. Such a
relabelling sends $\TT_n^k \mapsto \TT^{ak}_n$, and since the replica theory is invariant under this transformation, I find:
\beq 
\langle \TT^{k_1}_n(x_1)\cdots \TT^{k_m}_n(x_m)\rangle
=\langle \TT^{a k_1}_n(x_1)\cdots \TT^{a k_m}_n(x_m)\rangle\,.
\label{scaling}
\eeq 
Since I can always choose\footnote{Note that if $g=\gcd(k,n)$ and $\gcd(a,n)=1$, then by the Chinese remainder theorem we can always find $a$ such that $a g\equiv k \mod n$.} $a$ coprime with $n$ such that $a g \equiv k \bmod n$,  every field $\mathcal{T}^k_n$ is related by a relabelling to the field $\mathcal{T}^g_n$. The latter factorizes exactly as
\begin{equation}
\TT^g_n=\bigotimes_{r=1}^{g}\TT^{(r)}_{\frac{n}{g}}\,,
\label{factor}
\end{equation}
where $\TT^{(r)}_{\frac{n}{g}}$ is a standard BPTF acting cyclically on the
$\frac{n}{g}$ copies $j= r, r+g, r+2g \ldots$. A special case is $g=1$, that is $n$ and $k$
coprime, when $\mathcal{T}^k_n$ is just a relabelling of $\mathcal{T}_n$. This implies that the conformal dimension of $\mathcal{T}^k_n$ depends only on $g=\gcd(n,k)$ and is given by 
\beq 
\Delta_n^{(k)}= g\Delta_{\frac{n}{g}}=\frac{c}{24}\left(n-\frac{g^2}{n}\right)\quad \mathrm{with}\quad g=\gcd(n,k)\,,
\eeq
and $\Delta_n$ defined by (\ref{dim}). In general, the conformal dimension of BPTFs over arbitrary permutations composed of cycles of length $n_i$ is given by $\sum_i \Delta_{n_i}$, a formula that is well known from the symmetric orbifold literature, see e.g. \cite{Lunin:2000yv,Pakman:2009zz,Dijkgraaf:1996xw}.

In correlators involving a single field and its conjugate, such as one-point
functions or two-point functions of the type $\langle\TT^k_n(0)\tilde{\TT}^k_n(r)\rangle$, we may restrict to $k=g$, that is to divisors of $n$. In correlators
involving fields with different values of $k$, only the simultaneous
relabelling presented in (\ref{scaling}) is allowed, and fields with the same $g$
are in general \emph{not} interchangeable.
For example, for $n=6$ the fields $\mathcal{T}^2_6$ and $\mathcal{T}^4_6$ have the same dimension, and by \eqref{scaling}
$\langle\TT^2_6(0)\tilde{\TT}^2_6(r)\rangle=
\langle\TT^4_6(0)\tilde{\TT}^4_6(r)\rangle$ with $a=5$. However, $\langle\TT^2_6(0)\,\tilde{\TT}^4_6(r)\rangle$ is mapped only to
$\langle\TT^4_6(0)\,\tilde{\TT}^2_6(r)\rangle$, and not to
$\langle\TT^2_6(0)\,\tilde{\TT}^2_6(r)\rangle$.

\medskip 

We know from CFT that the non-vanishing two-point functions are given by
\beq 
\bra \TT_n^{k}(0){\tilde\TT}_n^{k}(r)\ket = \frac{1}{r^{4 \Delta_n^{(k)}}}\,,
\label{2point}
\eeq
and with this normalization, the three-point functions are
\beqa 
&& \bra \TT_n^{k_1}(-r_1)\tilde{\TT}_n^{k_1+k_2}(0) \TT_n^{k_2}(r_2)\ket \nonumber\\
&& = \frac{C_{k_1 k_2}^{k_1+k_2}}{r_1^{2\Delta_n^{(k_1)}+2\Delta_n^{(k_1+k_2)}-2\Delta_n^{(k_2)}} r_2^{2\Delta_n^{(k_1+k_2)}+2\Delta_n^{(k_2)}-2\Delta_n^{(k_1)}} (r_1+r_2)^{2\Delta_n^{(k_2)}+2\Delta_n^{(k_1)}-2\Delta_n^{(k_1+k_2)}}}\,.
\label{11}
\eeqa 
Seen as partition functions, the correlators (\ref{2point}) and (\ref{11}) contain information not only about the critical point through the value of $c$ but also about the connectivity of the Riemann surface, through the value of $g$.

\medskip 

Using these fields, it is easy to define generalized R\'enyi entropies:
\beq 
S_n^{(k)}=\frac{1}{1-\frac{n}{k}}\log (\varepsilon^{4\Delta_n^{(k)}}\bra \TT_n^k(0)\tilde{\TT}_n^k(r)\ket) \,,
\eeq 
with generalized von Neumann entropies $
S^{(k)}=\lim_{n \rightarrow k} S_n^{(k)}= k\, \frac{c}{3}  \log \frac{r}{\varepsilon}$. 
These quantities are clearly just a rewriting of the standard functions, with $S^{(k)}= k S$, or equivalently, in the geometric picture, they are the entropies associated with $k$ disconnected Riemann surfaces with $\frac{n}{k}$ sheets each. 

Similarly, and less trivially, we can define generalized logarithmic negativities of adjacent intervals, by considering the case $k_1=k_2=k$ of the formula (\ref{11}). If $\frac{n}{k}$ is even, then $2k={\rm{gcd}}(n,2k)$. Taking the limit 
\beq 
\lim_{n_k\rightarrow 1} \log \bra \TT_n^{k}(-r_1)\tilde{\TT}_n^{2k}(0) \TT_n^{k}(r_2)\ket = \frac{c}{3}\left(k^2-\frac{1}{4}\right)\log\left(\frac{r_1 r_2}{r_1+r_2}\right) + \frac{c}{6}(k^2-1)\log(r_1+r_2)+ \alpha_1\,,
\label{neggen}
\eeq 
where $n_k \rightarrow 1$ means that I take the limit $n$ to 1 from $n$ a multiple of $k$. For $\frac{n}{k}$ odd we have instead that $\Delta_n^{(k)}= \Delta_n^{(2k)}$, since $k={\rm gcd}(n,k)={\rm gcd}(n,2k)$ so we get  
\beq 
\lim_{n_k\rightarrow 1} \log \bra \TT_n^{k}(-r_1)\tilde{\TT}_n^{2k}(0) \TT_n^{k}(r_2)\ket =  \frac{c (k^2-1)}{12} \log\left(r_1 r_2(r_1+r_2)\right)+ \alpha_2\,.
\eeq 
Here $\alpha_{1,2}$ are constants containing the dependence on the three-point coupling.
These formulae provide neat generalizations of those found in \cite{negativity1,negativity2}, which are recovered for $k=1$. As with the generalized entropies, but less trivially, I now have a quantity that shares properties with the logarithmic negativity, in particular, depends on the central charge $c$, but also contains geometric information about the structure of the Riemann surface through the index $k$. 

Further exact results in CFT would require the study of higher-point functions, such as four-point functions which are notoriously complicated functions (see e.g. \cite{disco1,Rockwood:2022hey}). I turn instead to massive theories where the form factor technique will allow us to explore other features of the two-point functions (\ref{cnk}).

\section{Generalized Measures in Massive Integrable QFTs}
\label{Sec3}
The form factor technique developed in the 70s \cite{KW,smirnovbook} and extended to BPTFs in \cite{entropy} is the most efficient way to compute two-point functions of the type (\ref{cnk}) in the vacuum. This has been done by now for many massive IQFTs and physical situations (see e.g. \cite{nexttonext,higher,BCD}) and, in particular, also for limiting cases of the logarithmic negativity \cite{ourneg,davide}. The calculation presented in \cite{ourneg} will inspire the next subsection. For now, let us recall a few basic facts about the original BPTF $\TT_n$ (that is $\TT_n^k$ with $k=1$) \cite{entropy}. For simplicity, in this paper I will consider only IQFTs with a single particle spectrum and no bound states. This includes free fermions, free bosons, the sinh-Gordon model \cite{ssg2,ssg3} and its generalization, the staircase model \cite{roaming}. 

A two-point function in the vacuum can be expressed as a sum over form factor contributions. I write the $p$-particle form factor as the matrix element  ${}_n \bra 0|\TT_n(0)|\theta_1,\ldots,\theta_p\ket_n^{j_1\ldots j_p}$ between the replicated vacuum ${}_n \bra 0|$ and a replicated excited state of $p$ particles with rapidities $\theta_1,\ldots, \theta_p$ and copy numbers $j_1,\ldots, j_p$. For a single-particle theory the only difference between particles is their rapidities and copy numbers so these are the only parameters needed to characterize the form factors.  For the purposes of this work, I will be only interested in two-particle form factors, which depend on the rapidity difference, hence a single rapidity variable. 

Let $f_n(\theta)$ be the normalized (by the vacuum expectation value $\bra \TT_n\ket$) two-particle form factor of identical particles living in copy 1 defined as:
\beq 
f_n(\theta_1-\theta_2):= \frac{{}_n \bra 0| \TT_n(0)|\theta_1,\theta_2\ket_n^{11}}{\bra \TT_n\ket}\,,
\label{fn}
\eeq 
and let 
\beq 
f^{j_1j_2}_n(\theta_1-\theta_2):=  \frac{{}_n \bra 0|\TT_n(0)|\theta_1,\theta_2\ket_n^{j_1j_2}}{\bra \TT_n\ket}\,,
\label{fnj1j2}
\eeq 
so that $f_n(\theta):=f_n^{11}(\theta)$. 
It is known since the original work \cite{entropy} that replica permutation symmetry in conjunction with the usual form factor equations imply a simple relationship between the form factors of particles in different copies and the form factor (\ref{fn}). More precisely 
\beq 
f_n^{1 j}(\theta)\equiv f_n(-\theta+ 2\pi i (j-1))\quad {\mathrm{for}} \quad j> 1.
\eeq 
Furthermore, there is a simple relationship, via conjugation between the form factors of $\TT_n$ and those of $\tilde{\TT}_n$. Denoting the latter by $\tilde{f}_n^{j_1 j_2}(\theta)$ we have that 
\beq 
{\tilde f}_n^{1 j}(\theta)\equiv f_n(\theta+ 2\pi i (j-1)).
\eeq 
Finally, I note that  fixing one of the copies to $1$ represents no loss of generality, since due to replica permutation symmetry the form factors are  invariant under an overall shift of the copy indices: $f_n^{1 j}(\theta)= f_n^{j_1 j_2}(\theta)$ for $j_2=j+j_1-1$.

The nature of the form factor expansion is such that for large distances $r$ between fields and after some standard manipulation (see \cite{entropy} for details) the leading contribution to the large-distance expansion of the two-point function takes the form\footnote{There is caveat. In fact this is the leading contribution only for theories where the one-particle form factor is vanishing. This is true for free theories and for sinh-Gordon, because of $\mathbb{Z}_2$ symmetry.}
\beq 
 c_n^{1,1}(r)  \approx  \sum_{j_1, j_2=1}^n \frac{1}{(2\pi)^2} \int_{-\infty}^\infty d\theta  \, 
|f_n^{j_1 j_2}(\theta)|^2 K_0(2m r \cosh \frac{\theta}{2}),
\eeq 
and using the properties that I have just been discussing this can be expressed as 
\beq 
c_n^{1,1}(r) \approx  \sum_{j=0}^{n-1} \frac{n}{(2\pi)^2} \int_{-\infty}^\infty d\theta  f_n(-\theta+2\pi i j) (f_n)^*(-\theta-2\pi i j) K_0(2m r \cosh \frac{\theta}{2})\,,
\eeq
where the Bessel function $K_0(z)$ naturally gives rise to the typical exponential decay of correlators in gapped theories and the $*$ indicates complex conjugation.  As discussed in detail in \cite{entropy} the contribution above has particularly interesting properties in the limit $n\rightarrow 1$ which 
can be computed by turning the sum over $j$ into a contour integral. For the standard BPTF this leads to the well-known result that the von Neumann entropy has a large distance leading correction to saturation which is exponentially decaying with decay rate $2m$. This correction can be derived from general QFT arguments \cite{next} which do not require integrability. In \cite{ourneg} it was shown that similar universal large-distance scaling can be found for two correlation functions that arise as particular limits of the negativity, namely  $\bra \TT_n(0)\TT_n(r)\ket$ and $\bra \TT_n(0)\tilde{\TT}_n^2(r)\ket$. In particular, the latter correlator exhibits exponential decay with decay rate $\sqrt{3} m$, that is an irrational multiple of $m$ (this has been recently confirmed numerically \cite{Zambotti:2026vpm}). In the next subsection I carry out an analogous computation for a more general two-point function. I consider the correlation function $\bra\TT_n(0) \tilde{\TT}_n^k(r) \ket$ and choose $k=\gcd(n,k)$. For $k=1$ this gives the standard correlator in equation (\ref{5}), which is proportional to $\Tr \rho_A^n$. For $k=2$ we recover instead $\Tr (\rho_{A\cup B}^{T_B})^n$ which involves the  reduced density matrix of subsystem $A\cup B$ partially transposed over the degrees of freedom of subsystem $B$, the kind of object that is involved in the definition of the negativity \cite{VW} in the limit of adjacent regions. In fact, when the region $B$ is finite, the relevant correlator is (\ref{neggen}) with $k=1$ and represents a partition function on a Riemann surface with two branch cuts and sheets connected via the permutations $\sigma_1-\sigma_{n-2}-\sigma_1$. In our case, the correlator $\bra\TT_n(0) \tilde{\TT}_n^k(r) \ket$ is the limit of $\bra\TT_n(0) \tilde{\TT}_n^k(r_1) \TT_n^{k-1}(r_2)\ket$, when $r_1\rightarrow r_2\rightarrow \infty$ and can be associated with a partition function on Riemann surface with branch cuts connected via the permutations $\sigma_1-\sigma_{n-k}-\sigma_{k-1}$. We can see that this is a particular generalization of the negativity of adjacent intervals. 

\subsection{Generalized Replica Negativities}
\label{correlation}
Let us consider here the normalized two-point function $c_n^{1,k}(r)$ as defined in (\ref{cnk}):
\beq 
\frac{\bra\TT_n(0) \tilde{\TT}_n^k(r) \ket}{\bra \TT_n\ket \bra \TT_n^k\ket}-1\,.
\label{ratio}
\eeq 
In this section I will restrict to the case when $k={\rm gcd}(n,k)\neq 1$ with $k\in \mathbb{Z}^+$.
In this case $g$ is replaced by $k$ in formula (\ref{factor}) and we have $ \bra \TT_n^k\ket = \bra \TT_{\frac{n}{k}}\ket^k$ so that if an expression for $\bra \TT_n\ket$ is known for generic $n$ (as for instance for the free Fermion and Boson) then, the value of $\bra \TT_n^k \ket$  can also be obtained. For the theories I consider here, $\mathbb{Z}_2$ symmetry implies that the first non-trivial contribution comes from the two-particle form factors and provides a generalization of some of our results in \cite{ourneg} (where we studied the case $k=2$). As we will see, having general values of $k$ leads to rather more involved contributions.  For the type of theories considered above and following similar arguments as for the negativity in \cite{ourneg} since the two-particle form factors of $\TT^{k}_{n}$ vanish unless the copy numbers satisfy $j_2=j_1+km$ with $m \in \mathbb{Z}$, the leading contribution to the normalized correlation function can be written as
\beq 
c_n^{1,k}(r)\approx \frac{n}{(2\pi)^2} \int_{-\infty}^\infty d\theta \sum_{j=0}^{\frac{n}{k}-1} f_{n}(-\theta+2\pi i k j) (f_{\frac{n}{k}})^*(-\theta-2\pi i j) K_0(2m r \cosh \frac{\theta}{2})\,.
\label{sum}
\eeq
The sum (\ref{sum}) can be computed as usual via the cotangent trick, which also provides an analytic continuation from integer values of $\frac{n}{k}$ greater than 1 to real positive values of $\frac{n}{k}$. We can write
\beqa
  \mathcal{S}_k(\theta)&:=&\sum_{j=0}^{\frac{n}{k}-1} f_{n}(-\theta+2\pi i k j) (f_{\frac{n}{k}})^*(-\theta-2\pi i j)\nonumber\\
  &=&\frac{1}{2\pi i }\oint d z \pi \cot (\pi z) \, s_k(\theta,z)-\pi \sum_i \cot (\pi z_i)  \, \, \mathrm{Res}(s_k(\theta,z=z_i))\,,
  \label{24}
\eeqa 
where $s_k(\theta,z)=f_{n}(-\theta+2\pi i k z) (f_{\frac{n}{k}})^*(-\theta-2\pi i z)$, $z_i$ are poles of the form factors $f_n, f_{\frac{n}{k}}$ that fall within the contour, and the contour is a rectangle with corners at $\pm i L$ and $\pm iL+\frac{n}{k}$, $L\rightarrow \infty$\footnote{As usual, we should think of the contour as slightly shifted, avoiding the points $0,\frac{n}{k}$ on the vertical lines.}.  Therefore, the only contributions of interest are those resulting from the kinematic poles of the form factors involved. There are four such poles within the contour, namely\footnote{$z_1, z_2$ are obtained by imposing that $-\theta+2\pi i k z=i\pi$ or $=i\pi(2n-1)$ while $z_3, z_4$ are obtained by requiring that $-\theta-2\pi i z=-i\pi$ or $=-i\pi(2\frac{n}{k}-1)$.}
\beq 
z_1=\frac{1}{2k}+\frac{\theta}{2\pi i k}, \quad z_2=\frac{n}{k}-\frac{1}{2k}+\frac{\theta}{2\pi i k}, \quad
z_3=\frac{1}{2}-\frac{\theta}{2\pi i}, \quad z_4=\frac{n}{k}-\frac{1}{2}-\frac{\theta}{2\pi i}.
\eeq 
giving
\beqa 
&& -\pi \sum_{i=1}^4 \cot (\pi z_i)  \, \, \mathrm{Res}(s_k(\theta,z=z_i))=-\frac{1}{2k} \cot\left(\frac{\pi}{2k}+\frac{\theta}{2 k i}\right) (f_{\frac{n}{k}})^*\left(-\frac{i\pi}{k}-\theta\left(1+\frac{1}{k}\right)\right)\nonumber\\
&& \qquad + \frac{1}{2k}  \cot\left(\frac{\pi n}{k}-\frac{\pi}{2k}+\frac{\theta}{2 k  i}\right) (f_{\frac{n}{k}})^*\left(-\frac{2\pi i n}{k}+\frac{i\pi}{k}-\theta\left(1+\frac{1}{k}\right)\right)\nonumber\\
&& \qquad -\frac{1}{2} \cot\left(\frac{\pi}{2}-\frac{\theta}{2 i} \right) f_n\left(i\pi k - \theta(1+k)\right) \nonumber\\
&& \qquad + \frac{1}{2} \cot\left(\frac{\pi n}{k}-\frac{\pi}{2}-\frac{\theta}{2 i} \right) f_n\left( 2 \pi i n - i \pi  k - \theta(1+k)\right),
\eeqa 
using the property $f_n(2 \pi i n+ x)=f_n(-x)$ and the periodicity of the cotangent (and the fact that $n/k$ is an integer) the above simplifies to
\beqa 
-\pi \sum_{i=1}^4 \cot (\pi z_i)  \, \, \mathrm{Res}(s_k(\theta,z=z_i))&=&-\frac{1}{2k} \cot\left(\frac{\pi}{2k}+\frac{\theta}{2 k i}\right) (f_{\frac{n}{k}})^*\left(-\frac{i\pi}{k}-\theta\left(1+\frac{1}{k}\right)\right)\nonumber\\
&& - \frac{1}{2k}  \cot\left(\frac{\pi}{2k}-\frac{\theta}{2 k  i}\right) (f_{\frac{n}{k}})^*\left(-\frac{i\pi}{k}+\theta\left(1+\frac{1}{k}\right)\right)\nonumber\\
&&-\frac{1}{2} \tan\left(\frac{\theta}{2 i} \right) f_n\left(i\pi k - \theta(1+k)\right) \nonumber\\
&& + \frac{1}{2} \tan\left(\frac{\theta}{2 i} \right) f_n\left( i \pi  k +\theta(1+k)\right). \label{Res}
\eeqa 
This means that the analytically continued sum $\mathcal{S}_k(\theta)$ is the sum of the above plus the contour integral in (\ref{24}). A general property of the contour integral is that the contributions over horizontal segments cancel out due to the asymptotic properties of the form factors for large $L$. This leaves the two vertical pieces, which can be grouped together by using
\beqa 
s_k(\theta,z+\frac{n}{k})= S(\theta+2\pi i z k)S(\theta-2 \pi i z) s_k(\theta,z)\,,
\eeqa 
where $S(\theta)$ is the two-body scattering matrix resulting from using the monodromy properties of the form factor\footnote{I used: $f_n(\theta)=S(\theta)f_n(-\theta)=f_n(-\theta+2\pi i n)$.}. This gives the contribution
\beq 
\frac{1}{2\pi i} \oint d z \pi \cot (\pi z) \, s_k(\theta,z)= -\frac{1}{4\pi i} \int_{-\infty}^\infty d\beta \coth\frac{\beta}{2}(S(\theta-\beta k) S(-\theta-\beta)-1)s_k(\theta,\frac{\beta}{2\pi i})\,,
\eeq 
This contribution vanishes in two important cases: (1) For free theories and generic values of $n, k$, because the $S$-matrix is $\pm 1$; (2) In the limit $n_k\rightarrow 1$, because in this limit the form factor $f_{1}(\theta)=0$. Since these contributions must be integrated over $\theta$ we may change variables $\theta \rightarrow -\theta$ to make the first two and the last two terms in (\ref{Res}) identical. This gives 
\beqa
&&\int_{-\infty}^\infty d\theta \, \mathcal{S}_k(\theta) K_0(2m r \cosh \frac{\theta}{2})\nonumber\\
&& 
=-\frac{1}{4\pi i} \int_{-\infty}^\infty d\theta \,\int_{-\infty}^\infty d\beta \coth\frac{\beta}{2}(S(\theta-\beta k) S(-\theta-\beta)-1)s_k(\theta,\frac{\beta}{2\pi i})K_0(2m r \cosh \frac{\theta}{2})\nonumber\\
&&-\frac{1}{k} \int_{-\infty}^\infty d\theta \cot\left(\frac{\pi}{2k}+\frac{\theta}{2 k i}\right) (f_{\frac{n}{k}})^*\left(-\frac{i\pi}{k}-\theta\left(1+\frac{1}{k}\right)\right) K_0(2m r \cosh \frac{\theta}{2})\nonumber\\
&&+ \int_{-\infty}^\infty d\theta \tan\left(\frac{\theta}{2 i} \right) f_n\left(  i \pi  k +\theta(1+k)\right) K_0(2m r \cosh \frac{\theta}{2}). \label{result}
\eeqa 
Due to the asymptotic property of the Bessel function, 
\beq 
K_0(z)\sim \sqrt{\frac{\pi}{2z}} e^{-z}\,,
\eeq 
these types of integrals have leading large $mr$ scaling which is exponentially decaying as $e^{-2mr}$, typically damped by a factor which depends on the small $\theta$ behaviour of the other terms in the integrand. This natural scaling can however change quite radically when considering the limit $n_k\rightarrow 1^+$. In this limit, only the middle integral in (\ref{result}) gives a non-vanishing contribution as $f_1(\theta)$ vanishes\footnote{This is true as long as $k\neq 1$. As shown in \cite{entropy}, for $k=1$ although the two form factors vanish at $n=1$ this limit is non-uniform at $\theta=0$ and they combine to produce a $\delta$-function distribution centred at $\theta=0$.}. However, there are additional contributions from this and the next integral which arise when taking account of poles of the integrand that cross or pinch the real line as $n_k\rightarrow 1^+$. In general $f_p(\theta)$ has poles at
\beq
\theta=i \pi (2 p \ell \pm 1) \quad \mathrm{for} \quad \ell\in \mathbb{Z}\,.
\label{32}
\eeq 
This means that the integrands above have poles at the following values of $\theta$:
\beq 
\theta_1^\ell=i \pi \left(\frac{2n\ell}{1+k}-1 \right), \quad \theta_2^\ell=i \pi \left(\frac{2n\ell}{1+k}+\frac{k-1}{k+1} \right) \quad  \mathrm{for} \quad \ell \in \mathbb{Z},
\eeq 
for the first integral with $p=\frac{n}{k}$, and
\beq 
\theta_3^\ell=i \pi \left(\frac{2n\ell}{1+k}-1 \right), \quad \theta_4^\ell=i \pi \left(\frac{2n\ell}{1+k}-\frac{k-1}{k+1} \right) \quad \mathrm{for} \quad  \ell \in \mathbb{Z}.
\eeq 
for the second integral, with $p=n$. The residues of $(f_{\frac{n}{k}})^*\left(-\frac{i\pi}{k}-\theta\left(1+\frac{1}{k}\right)\right)$ at the poles $\theta_{1,2}^\ell$ are given by
\beq
\frac{(-1)^\ell i k}{k+1},
\label{res1}
\eeq 
and the residues of $f_n\left(  i \pi  k +\theta(1+k)\right) $ at the poles $\theta_{3,4}^\ell$ are given by:
\beq
\frac{(-1)^\ell i}{k+1}.
\label{res2}
\eeq
The family of poles in \eqref{32} contain the true kinematic poles (inside the physical strip) at $i\pi$ and $i\pi(2p-1)$, which correspond to $\theta_1^1$ and $\theta_3^1$, respectively. I will show below that these two poles, with the corresponding residues above, are the ones giving the leading contribution to the connected two-point function at large distances. That result is therefore universal for single-particle theories with no bound states. There is a caveat for the remaining poles, namely their associated residues are only (\ref{res1})-(\ref{res2}) for free theories. This is because they are outside the physical strip and in order to move them back to the physical strip and then compute the residues, I need to employ the equations in footnote 5, that is, the residues, in general contain $S$-matrix factors evaluated at rational multiples of $2\pi i$, and these factors are theory dependent when the $S$-matrix is non-trivial, such as the sinh-Gordon model. I do not present the details here, because my main interest is the leading correction, which is universal.

Consider first the poles $\theta_1^\ell$. For $\ell<0$ and $n$ large it is clear that these poles are in the lower half plane and that they remain there as $n_k\rightarrow 1^+$. Therefore they do not cross the line and do not give additional contributions. However, for $\ell>0$ there are poles that cross the line from the upper to the lower half plane as $n_k\rightarrow 1^+$. This occurs whenever $2\ell-k-1<0$ or $\ell<\frac{k+1}{2}$ and for $\ell=\frac{k+1}{2}$ there will be a pole that pinches the real line and contributes half the residue. More precisely, we have that the poles
\beq 
\theta_1^\ell \quad \mathrm{with} \quad \ell=1,2,\ldots, \left[\frac{k}{2}\right],
\eeq 
cross the real line, contributing their residues to the integral. For $k$ odd, the pole at $\ell=\frac{k+1}{2}$ pinches the real line, contributing half of its residue to the integral. 

Similarly, the poles $\theta_2^\ell$ with $\ell>0$ are in the upper half plane and remain there as $n_k\rightarrow 1^+$ (recall that $k\geq 2$). For $\ell<0$ however they may cross the real line. This will occur whenever
$2\ell+k-1>0$, that is $-\ell<\frac{k-1}{2}$.  In summary, 
\beq 
\theta_2^\ell \quad \mathrm{with} \quad -\ell=1,2,\ldots, \left[\frac{k}{2}\right]-1,
\eeq 
cross the real line, contributing their residues to the integral. For $k$ odd, the pole at $-\ell=\frac{k-1}{2}$ pinches the real line and contributes half of the corresponding residue. Putting all these contributions together I find that the sum of residues from poles that cross or pinch the real line to the first integral in (\ref{result}) is given by
\beqa 
&& \sum_{\ell=1}^{\left[\frac{k}{2}\right]}\frac{(-1)^\ell}{2\pi (k+1)}\cot \frac{\pi \ell}{k(k+1)} K_0(m_k^\ell \, r)-\sum_{\ell=1}^{\left[\frac{k}{2}\right]-1} \frac{(-1)^\ell}{2\pi (k+1)}\cot \frac{\pi (k-\ell)}{k(k+1)} K_0(m_k^{\ell+1} \, r)\nonumber\\
&& + \frac{1}{2\pi (k+1)}\cos\frac{(k+1)\pi}{2}\cot \frac{\pi}{2k} K_0\left(2 m r\right)\,,
\eeqa 
where I introduced the mass scales:
\beq 
m_k^\ell:= 2 m \sin \frac{\pi \ell}{k+1}\,.
\eeq 
Notice that the last term which comes from the poles that pinch the axes only gives a contribution for $k$ odd. 
A similar analysis can be performed for the poles $\theta_3^\ell$ and $\theta_4^\ell$ of the second integral. In this case it is clear that there are crossings only for $\ell>0$ and they occur as follows: 
\beq 
\theta_3^\ell \quad \mathrm{with} \quad \ell=1,2,\ldots, \left[\frac{k}{2}\right],
\eeq 
cross the real line, contributing their residues to the integral.  For $k$ odd, the pole at $\ell=\frac{k+1}{2}$ pinches the real line, contributing half of its residue to the integral above.  The poles $\theta_4^\ell$ are instead: 
\beq 
\theta_4^\ell \quad \mathrm{with} \quad \ell=1,2,\ldots, \left[\frac{k}{2}\right]-1,
\eeq 
which cross the real line, contributing their residues to the integral, and (for $k$ odd) there is one further pole for $\ell=\frac{k-1}{2}$ pinches the real line. Putting all these contributions together I find that the sum of residues from poles that cross or pinch the real line to the second integral in (\ref{result}) is given 
by
\beqa 
&& -\sum_{\ell=1}^{\left[\frac{k}{2}\right]-1}\frac{(-1)^\ell}{2\pi (k+1)}\tan \frac{\pi (2\ell-k+1)}{2(k+1)} K_0\left(2 m r \cos \frac{\pi (2\ell-k+1)}{2(k+1)}\right)\nonumber\\
&& -\sum_{\ell=1}^{\left[\frac{k}{2}\right]}\frac{(-1)^{\ell+1}}{2\pi (k+1)}\cot \frac{\pi \ell}{k+1} K_0( m_k^\ell \, r).
\eeqa 
Since 
\beq 
\tan \frac{\pi (2\ell-k+1)}{2(k+1)} =-\cot \frac{\pi (\ell+1)}{k+1}\,,\qquad
\cos \frac{\pi (2\ell-k+1)}{2(k+1)} =\sin \frac{\pi (\ell+1)}{k+1}=m_k^{\ell+1}\,,
\eeq 
most terms in these sums cancel each other. In fact, the only term that survives is the $\ell=1$ contribution in the second sum
\beqa 
-\frac{1}{2\pi (k+1)}\cot \frac{\pi}{k+1} K_0(m_k^1 \, r ).
\eeqa 
Note that in this case, that is the for the poles $\theta_{3,4}^\ell$ of the last integral in formula (\ref{result}), the residues of the pinching poles turn out to be zero. Putting everything together
\beqa 
&& \lim_{n_k\rightarrow 1^+}  c^{1,k}_n (r)\approx \lim_{n_k\rightarrow 1^+} \frac{n}{(2\pi)^2}\int_{-\infty}^\infty d\theta \, \mathcal{S}_k(\theta) K_0(2m r \cosh \frac{\theta}{2}) \nonumber\\
&&= -\frac{1}{k(2\pi)^2} \int_{-\infty}^\infty d\theta \cot\left(\frac{\pi}{2k}+\frac{\theta}{2 k i}\right) (f_{\frac{1}{k}})^*\left(-\frac{i\pi}{k}-\theta\left(1+\frac{1}{k}\right)\right) K_0(2m r \cosh \frac{\theta}{2})\nonumber\\
&& +  \sum_{\ell=1}^{\left[\frac{k}{2}\right]}\frac{(-1)^\ell}{2\pi (k+1)}\cot \frac{\pi \ell}{k(k+1)} K_0( m_k^\ell \, r )-\sum_{\ell=1}^{\left[\frac{k}{2}\right]-1} \frac{(-1)^\ell}{2\pi (k+1)}\cot \frac{\pi (k-\ell)}{k(k+1)} K_0( m_k^{\ell+1} \, r )\nonumber\\
&& -\frac{1}{2\pi (k+1)}\cot \frac{\pi}{k+1} K_0( m_k^1 \, r )+\frac{1}{2\pi (k+1)}\cos\frac{(k+1)\pi}{2}\cot \frac{\pi}{2k} K_0\left(2 m r\right)\,.
\label{47}
\eeqa 
For $k=2$, leaving aside the integral, there are contributions from the first sum and the first term in the last line only, giving\footnote{Here we find for the first time the form factor $f_{\frac{1}{k}}(\theta)$ which is an unusual object in the theory of BPTFs, given that $1/k<1$. For the theories considered here, this function is always well defined. In the less trivial case of the interacting sinh-Gordon/staircase model, the known minimal form factor integral representations are convergent for positive real values of the replica index, including values below 1 \cite{entropy,MFF}.},
\beq 
-\frac{1}{6\pi} \cot \frac{\pi}{6} K_0(2m r \sin \frac{\pi}{3})-\frac{1}{6\pi} \cot\frac{\pi}{3} K_0(2 m r \sin \frac{\pi}{3})=-\frac{2}{3\sqrt{3}\pi} K_0(\sqrt{3} m r ),
\eeq 
which is the result obtained for the negativity of adjacent regions in \cite{ourneg}. For $k=3$ we get
\beqa 
&& -\frac{1}{8\pi}\cot\frac{\pi}{12} K_0(2m r \sin \frac{\pi}{4}) + \frac{1}{8\pi} \cot \frac{\pi}{6} K_0(2 m r) -\frac{1}{8\pi} \cot \frac{\pi}{4} K_0(2mr \sin \frac{\pi}{4})\nonumber\\
&&= -\frac{1}{8\pi} (3+ \sqrt{3}) K_0(\sqrt{2} m r) + \frac{\sqrt{3}}{8\pi} K_0(2m r).
\eeqa 
For large $mr$ the second Bessel function is subleading with respect to the first. Also, as discussed early, this subleading term is not universal but will have a different coefficient for an interacting theory and an additional contribution from the remaining integral. In general, it is easy to see that the leading exponential contribution for large $mr$ comes from the $\ell=1$ terms in the sum,
\beq 
\lim_{n_k \rightarrow 1} c_n^{1,k}(r)\approx -\frac{1}{2\pi (k+1)}\left(\cot \frac{\pi}{k+1} +\cot \frac{\pi}{k(k+1)}\right) K_0( m_k^1\, r ) \quad \mathrm{for} \quad m_k^1 \, r \gg 1
\eeq 
which decays exponentially at the rate $m_k^1$.
We see that, just as for the $k=2$ case, the limit $n_k\rightarrow 1^+$ has the effect of producing exponentially decaying corrections with decay rates smaller than $2m$ and,  given in all cases (except for $k=5$) by irrational values\footnote{The fact that $\sin\frac{\pi}{1+k}$ is irrational in all cases except $k=1,5$ is known as Niven's theorem \cite{Niven1956}.}. The case $k=5$ gives decay rate of $m$ and larger values of $k$ give decay rates smaller than $m$, tending to zero as $\frac{2m\pi}{k}$ as $k\rightarrow \infty$ limit. For $k$ large, the more precise statement is that the form factor expansion is rapidly convergent for $\frac{mr}{k}\gg 1$.
This is quite a special feature of the analytic continuation and the particular limit taken here. 

\section{Conclusion}
\label{conc}
In this paper I have proposed a construction of partition functions in multi-sheeted Riemann surfaces with branch cuts and non-trivial connectivity conditions. Such partition functions are expressed in terms of correlation functions of branch point twist fields associated with different kinds of permutations of the Riemann sheets. If the number of sheets (copies) is $n$, the fields I focused on are those associated with permutations which can be decomposed into $k$ cycles of length $\frac{n}{k}$. I have shown that:

\begin{itemize}
\item One can construct generalized bipartite measures of entanglement from these fields, which in the conformal case, scale universally in terms of the central charge and the number of cycles of the permutation. They therefore encapsulate information both about the critical point and about the geometry of the Riemann surface. Employing standard scaling arguments for the vacuum expectation values of local fields in massive quantum field theory\footnote{The expectation value of a local field $\mathcal{O}$ in a massive 1+1D quantum field theory near a quantum critical point scales as $\bra \mathcal{O}\ket \,\propto \,m^{2\Delta_{\mathcal{O}}}$ where $m$ is a fundamental mass scale, $\Delta_{\mathcal{O}}$ is the conformal dimension at the critical point and the correlation length is inversely proportional to the mass $m$.},  similar results are obtained where the length of the subsystems is replaced by a correlation length.
\item Using standard form factor techniques, I have computed the next-to-leading order correction in subsystem size to the correlator $\bra \TT_n(0) \tilde{\TT}^k_n(r)\ket$. I have shown that analytically continuing this function from $\frac{n}{k}$ integer to $n \in \mathbb{R}^+$ and then taking the limit when $n \rightarrow 1$, I obtain exponentially decaying corrections in $m r$, where the decay rate is typically an irrational number smaller than 2. This generalizes a similar result for the logarithmic negativity, where this irrational number was shown to be $\sqrt{3}$ \cite{ourneg}.
\item An interesting feature of the decay rates involved in formula (\ref{47}) is that they are of the form $m_k^\ell=2m\sin\frac{\pi \ell}{k+1}$ with $\ell=1,\cdots, [\frac{k}{2}]$, plus the decay rate $2m$. This is precisely the mass spectrum of $A_{k}$ affine Toda field theory \cite{Arinshtein:1979pb} and of the $\mathbb{Z}_{k+1}$ model \cite{Koberle:1979sg}, both theories with underlying $\mathbb{Z}_{k+1}$ symmetry. These mass scales emerge purely from the kinematic poles of $f_n(i\pi k+\theta(1+k))$ and $(f_{\frac{n}{k}})^*(-\frac{i\pi}{k}-\theta\left(1+\frac{1}{k}\right))$ which are dictated by the $\mathbb{Z}_{k+1}$ symmetry. Since they are dictated by kinematics and symmetry and independent of integrability, the mass scales $m_k^\ell$ are universal, similar to the derivation in \cite{next}. 

\item We have in general that $f_n(\theta)=f_n(-\theta+2\pi i n)$, so that $2\pi n $ is the quasi-period of the form factor and, in the usual construction, also represents the angle around the conical point of the $n$-sheeted Riemann surface \cite{Calabrese:2004eu,entropy}. In our case, one quasi-period $2 \pi n$ in the argument  of the form factors $f_n(i\pi k+\theta(1+k))$ and $(f_{\frac{n}{k}})^*(-\frac{i\pi}{k}-\theta\left(1+\frac{1}{k}\right))$ corresponds to a shift of $\frac{2\pi i n}{k+1}$ in the rapidity $\theta$, which becomes $\frac{2\pi i}{k+1}$ in the $n\rightarrow 1$ limit. In summary, the quasi-particle pairs in these form factors behave as if sitting around a conical point of total angle $\frac{2\pi}{k+1}$. That is the geometry of the orbifold $\mathbb{C}/\mathbb{Z}_{k+1}$.

\end{itemize}

As mentioned earlier, a recent use of a different type of generalized BPTF is in the computation of the multi-entropy \cite{multientropy}, a multi-partite entanglement measure. The generalization presented in that paper is fundamentally different from what I discussed here. The starkest difference being that the symmetry group is no longer $\mathbb{Z}_n$ but $\mathbb{Z}_n^{q-1}$. Each field now corresponds to $n^{q-2}$ cycles, rather than just one cyclic permutation as for the standard BPTF. Thus, the conformal dimension of these fields is $n^{q-2}\Delta_n$. The corresponding correlation functions are associated with multitrace objects that capture $q$-partite entanglement. They can also be interpreted as partition functions in multi-sheeted Riemann surfaces of higher genus, and this applies even to the simplest case of two-point functions.  

The fields considered here are clearly
not those employed in \cite{multientropy}, since I have not left the original BPTF paradigm of fields associated to permutations of $n$ copies. However, the $q$-cycle construction could be easily extended to the fields studied in the present work just by replacing cycles of length $n$ with other elements of the permutation group. The simplest candidate for this would be the field $\TT_n^2$ which could be related to a multi-entropy version of the negativity. 

\medskip
\medskip 
\noindent {\bf Acknowledgements:} I thank Erik Tonni for bringing the work \cite{multientropy} to my attention.

\bibliography{Ref}

\end{document}